\documentclass[a4paper,11pt]{article}
\usepackage{pos}
\usepackage[export]{adjustbox}
\usepackage{caption}

\newcommand{\Ga}{\,\text{Ga}}
\newcommand{\react}{\,\text{reactor}}
\newcommand{\eff}{\text{eff}}
\newcommand{\surv}{\text{surv}}
\newcommand{\mean}[1]{\langle#1\rangle}

\renewcommand{\vec}{\boldsymbol}

\title{Field-Theoretical Treatment of Neutrino Wave Packet Evolution with Distance}
\author[a]{Vadim Naumov}
\author*[a]{Dmitry Shkirmanov}

\affiliation[a]{Joint Institute for Nuclear Research,\\
  6 Joliot-Curie, Dubna, Russia}

\emailAdd{vnaumov@theor.jinr.ru}
\emailAdd{dmitry@shkirmanov.com}

\abstract{The field-theoretical $S$-matrix approach to neutrino propagation and oscillations assumes that
the initial and final particle states are wave packets, which are superpositions of plane waves, and treats
the neutrino as a purely virtual particle propagating over macroscopic distances.
Neutrino oscillations arise from the interference of macroscopic Feynman diagrams with intermediate
neutrinos of different masses. A duality is established between the modified neutrino propagator and the
effective neutrino wave packet evolving with time and distance. 
We predict the violation of the classical inverse-square law at sub-macroscopic or ultra-short 
macroscopic baselines (USBL), which are inaccessible in current experiments, as well as at 
macroscopic short baselines (SBL) via short-distance corrections to the long-baseline (LBL) asymptotics. 
Available data from former and current SBL reactor antineutrino experiments and from gallium-based 
solar neutrino detectors with artificial radioactive neutrino sources provide a consistent hint 
of this latter possibility.
}
\FullConference{
  43rd International Conference on High Energy Physics (ICHEP2026)\\
  30 July - 5 August 2026\\
  Natal, Brazil
}
 
\begin{document}

\maketitle

\section{Introduction}

The standard quantum-mechanical approach to neutrino oscillations suffers from several inconsistencies.
To overcome them, a quantum-field theoretical (QFT) framework
\cite{Kobzarev:1981ra, Giunti:1991ca, Grimus:1996av, Giunti:1997sk} was developed. 
One of the core ideas of Refs.~\cite{Giunti:1997sk, Giunti:1991ca, Grimus:1996av} was to use wave packets
instead of the usual asymptotically free single-particle states with definite momentum.
Below we employ a wave-packet state of the form:
\begin{equation}
    \label{WavePacketState}
    |\boldsymbol{p},s,x\rangle = \int\frac{d\boldsymbol{k}}{(2\pi)^32E_{\boldsymbol{k}}}\,
	\phi(\boldsymbol{k},\boldsymbol{p})e^{i(k-p)x}|\boldsymbol{k},s\rangle,
\end{equation}
which is characterized by the most probable momentum $\vec{p}$, spin projection $s$, and the space-time
coordinate $x$ of the wave-packet (WP) barycenter (center of symmetry).
The ket-vector $|\vec{k}, s\rangle = \sqrt{2E_{\vec{k}}}a_{\vec{k}s}^\dag|0\rangle$ 
is the standard single-particle Fock state with momentum $\vec{k}$ and energy 
$E_{\vec{k}} = \sqrt{|\vec{k}|^2 + m^2}$, while the Lorentz-invariant form-factor 
$\phi(\vec{k}, \vec{p})$ defines the WP shape in momentum space. 
In the plane-wave limit (PWL), the form-factor function reduces to the usual Dirac $\delta$-function: 
$\phi(\vec{k}, \vec{p}) \stackrel{\text{PWL}}{\longmapsto} (2\pi)^32E_{\vec{p}}\delta(\vec{k}-\vec{p})$. 
Here we adopt the contracted relativistic Gaussian packet (CRGP) model~\cite{Naumov:2020yyv}, 
which yields an explicit analytic expression for the coordinate representation
$\psi(\vec{p},x) = \int\frac{d\vec{k}}{(2\pi)^32E_{\vec{k}}}\phi(\vec{k},\vec{p})e^{ikx}$. 
Unlike Fock states, WP states carry information about particle coordinates, making 
them suitable for describing coordinate-dependent effects, including neutrino oscillations.
Within this framework, the transition amplitude is constructed conventionally as
\begin{equation}
\label{the_amplitude}
    \mathcal{A}_{\beta\alpha} = \langle\mathrm{\bf out}|\mathbb{S}|\mathrm{\bf in}\rangle
    \left(\langle\mathrm{\bf in}|\mathrm{\bf in}\rangle\langle\mathrm{\bf out}|\mathrm{\bf out}\rangle\right)^{-1/2},
\end{equation}
where the in- and out-states include WP states rather than plane-wave states. The formalism reproduces the standard 
oscillation pattern with certain modifications (see Ref.~\cite{Naumov:2020yyv}) and also predicts a deviation from the classical 
inverse-square law at long~\cite{Naumov:2013bea,Naumov:2017pgt,Naumov:2021vds} and short~\cite{Naumov:2022kwz} baselines.

The process under study can be represented by the macroscopic Feynman diagram shown in 
\begin{minipage}[t]{0.52\textwidth}
    \vspace{-0.5\baselineskip}
    Fig.~\ref{fig:diagram}. Here $X_s$ and $X_d$ denote the space-time regions where the neutrino is produced and detected.
    More precisely, these are the regions where the initial and final wave packets overlap in the source and detector,
    respectively (see~\cite{Naumov:2020yyv} for details). The initial states $I_{s,d}$ in the source $s$ and detector $d$ 
    consist of hadrons; the final states $F_{s,d}$ consist of hadrons $F'_{s,d}$ and a lepton $\ell^{\pm}_{\alpha, \beta}$. 
    The propagating neutrino mass eigenfields $\nu_j\ (j=1,2,3)$ act as purely virtual 
    particles. Within this approach, the oscillation phenomenon emerges from the 
    interference of macroscopic Feynman diagrams with different massive neutrinos in the 
    intermediate state, completely bypassing the need for flavor neutrino states. The process 
    amplitude is given by~\eqref{the_amplitude}, where only the first non-vanishing term 
    is taken into account. The external WP states are given by Eq.~\eqref{WavePacketState},\hfill\linebreak\vspace{-0.5\baselineskip}
\end{minipage}%
\hfill%
\begin{minipage}[t]{0.48\textwidth}
    \vspace{0pt}
    \centering
    \includegraphics[width=0.845\linewidth]{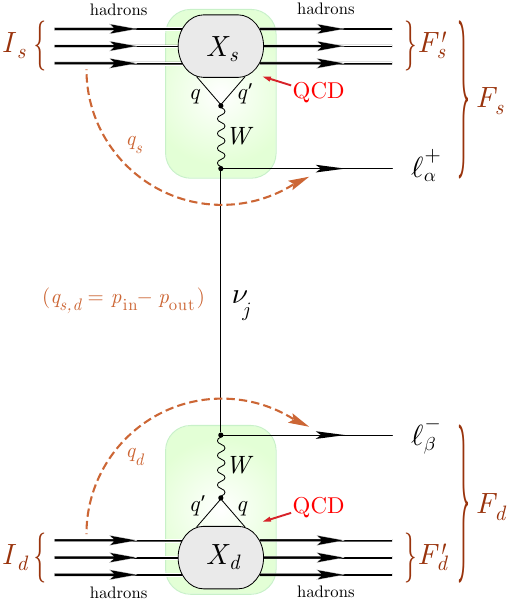}

    \vspace{4mm}

    \refstepcounter{figure}\label{fig:diagram}\vspace{-5pt}
    \small\noindent
    \textbf{Figure \thefigure:} Macroscopic Feynman diagram\vspace*{0pt}
\end{minipage}
and the virtual neutrino $\nu_j$ is described by a propagator.
The interaction Lagrangian is the Standard Model Lagrangian phenomenologically extended to include neutrino masses.

\section{Distance dependence of the amplitude and inverse-square-law violation}

By developing the approach described above, one finds that the distance dependence of the amplitude is governed by 
the wave-packet-modified neutrino propagator, or ``overlap propagator'', which enters the transition amplitude
\eqref{the_amplitude} as an integral factor:
\begin{equation}
\label{propagator_general}
J(X)=\int\frac{d^4{q}}{(2\pi)^4}\;\frac{\widetilde\delta_s(q-q_s)\widetilde\delta_d(q+q_d)(\hat{q}+m)e^{-i{q{ X}}}}{{q}^2-m^2+i\epsilon}.
\end{equation}
Here $q_{s,d}$ are the momentum transfers at the source and detector, $X=(T, \vec{L})$ is the 4-vector of the space-time
separation between the source and detector vertices, $m$ is the neutrino mass, and
\[
\widetilde{\delta}_{s,d}(K)
= \int\frac{d^4x}{(2\pi)^4}\exp\left(iKx-\mathfrak{R}_{s,d}^{\mu\nu}x_{\mu}x_{\nu}\right)
= \dfrac{1}{(4\pi)^2\sqrt{\vert\mathfrak{R}_{s,d}\vert}}\exp\left(-\dfrac{1}{4}\widetilde{\mathfrak{R}}_{s,d}^{\mu\nu}K_{\mu}K_{\nu}\right)
\]
(for arbitrary 4-momentum $K$) are the invariant ``smeared'' $\delta$-functions, responsible for energy-momentum conservation
at the vertices of the macrodiagram and defined through the so-called overlap tensors
$\mathfrak{R}_{s,d}=\vert\vert\mathfrak{R}_{s,d}^{\mu\nu}\vert\vert$ and inverse overlap tensors 
$\widetilde{\mathfrak{R}}_{s,d}=\vert\vert\widetilde{\mathfrak{R}}_{s,d}^{\mu\nu}\vert\vert$, 
$\widetilde{\mathfrak{R}}_{s,d}^{\mu\nu} \stackrel{\text{def}}{=} \big(\mathfrak{R}_{s,d}^{-1}\big)_{\mu\nu}$.

The overlap propagator \eqref{propagator_general} can be evaluated for both long-baseline (LBL) asymptotics 
($L=|\vec{L}| \gg L_0^{\text{(LBL)}} \equiv L_0$)  \cite{Naumov:2013bea} 
and ultra-short-baseline (USBL) asymptotics ($L \ll L_0^{\text{(USBL)}} \equiv L_0'$) \cite{Naumov:2022kwz}:
\begin{gather}
    \label{AveragedProbability_Simplified_mod4}
    \frac{N_{\beta\alpha}}{\tau_d} = \sum\limits_{\text{spins}}\int{d}\vec{x}\int{d}\vec{y}\int{d}\mathfrak{P}_s\int{d}\mathfrak{P}_d
    \int{d}\vert\vec{q}\vert\frac{\mathcal{P}_{\alpha\beta}\left(\vert\vec{q}\vert,\vert\vec{y}-\vec{x}\vert\right)}{4(2\pi)^3{\vert\vec{y}-\vec{x}\vert^2}}
 \left(1-{ \text{ISLV corrections}}\right),\\
    \begin{aligned}
        d\mathfrak{P}_s = &\ \prod\limits_{a{\in}I_s}\frac{ d\vec{p}_a f_a(\vec{p}_a,s_a, \vec x)}{(2\pi)^32E_a}
        \prod\limits_{b{\in}F_s}\frac{ d\vec{p}_b }{(2\pi)^32E_b}  (2\pi)^4{\delta}_s(q-q_s)\vert{M}_s\vert^2,   \nonumber    \\
        d\mathfrak{P}_d = &\ \prod\limits_{a{\in}I_d}\frac{ d\vec{p}_a f_a(\vec{p}_a,s_a,\vec y)}{(2\pi)^32E_a}
        \prod\limits_{b{\in}F_d}\frac{[d\vec{p}_b]}{(2\pi)^32E_b}  (2\pi)^4{\delta}_d(q+q_d)\vert{M}_d\vert^2.
    \end{aligned}
\end{gather}
Here $\tau_d$ is the detector exposure time, and the integration over $\vec x$ and $\vec y$ runs over the spatial volumes of
the source and detector devices, respectively. The function $\mathcal{P}_{\alpha\beta}$ is the QFT-modified neutrino 
transition probability (which reproduces the standard oscillation scheme with some modifications, see~\cite{Naumov:2020yyv}),
and $f_a$ is the space-time coordinate-, momentum-, and spin-dependent distribution function for the initial particles 
$a \in I_{s,d}$; $M_{s,d}$ are the usual (Standard Model) matrix elements.
The functions 
\[
\delta_{s,d}(K)
= \frac{1}{(2\pi)^2\sqrt{|\Re_{s,d}|}}\exp\left(-\frac{1}{2}\widetilde{\Re}_{s,d}^{\mu\nu}K_{\mu}K_{\nu}\right)
= (8\pi)^2\sqrt{|\Re_{s,d}|}\left[\widetilde{\delta}_{s,d}(K)\right]^2 
   ~ \stackrel{\text{PWL}}{\longmapsto} ~ \delta(K)
\]
are other smeared $4D$ $\delta$-functions, which (like $\widetilde{\delta}_{s,d}(K)$) become $\delta(K)$ in the plane-wave limit.
Square brackets around $d\vec{p}_b$ denote that we do not average over the momenta of the final particles in the detector.
The factor $\vert\vec{y}-\vec{x}\vert^2 = \vert\vec{L}\vert^2$ in the denominator of the integrand in 
\eqref{AveragedProbability_Simplified_mod4} accounts for the classical inverse-square law (ISL), and the
``ISLV corrections'' represent the quantum ISL-violating effects. These corrections differ for long-baseline (LBL) and
ultra-short-baseline (USBL) asymptotics, leading to the following distance dependence of the event rate:
\begin{alignat*}{4}
	& \text{\bf Long-baseline (LBL):~}        && \quad dN_\nu &&\propto \frac{1}{|\vec{L}|^2} \bigg(1-\frac{L_{0}^2}{|\vec{L}|^2}+\dots\bigg), && \quad |\vec{L}| \gg L_0, \\
	& \text{\bf Ultra-short-baseline (USBL):} && \quad dN_\nu &&\propto \frac{1}{|\vec{L}|^2} \bigg(1-\frac{|\vec{L}|^2}{ L_0'^2}+\dots\bigg), && \quad |\vec{L}| \ll L_0'.
\end{alignat*}
Evidently, the terms in parentheses violate the inverse-square law, leading to a \emph{reduction} of the expected event rate
in the detector. Here $L_0$ and $L_0'$ are (generally different) parameters that define the scales at which LBL and USBL
violations occur, respectively.
\begin{equation}
    \label{L0}
    L_0 \sim L_0' \sim \langle E_\nu \sigma_{\eff}^{-2}(E_\nu) \rangle \approx 20 \left\langle \left(\frac{E_\nu}{1\;\text{MeV}}\right) \left[\frac{\sigma_{\eff}(E_\nu)}{1\;\text{eV}}\right]^{-2}\right\rangle\;\text{cm},
\end{equation}
where $E_\nu$ is the neutrino energy, and $\sigma_{\eff}$ is the effective neutrino wave-packet spread in momentum space. 
This spread is defined by the momentum spreads, masses, and momenta of all in- and out-particles in the diagram shown
in Fig.~\ref{fig:diagram}.

\section{Analysis of experiments and search for Inverse Square Law Violation}

\begin{figure}[h!]
\centering
\includegraphics[width=0.83\linewidth]{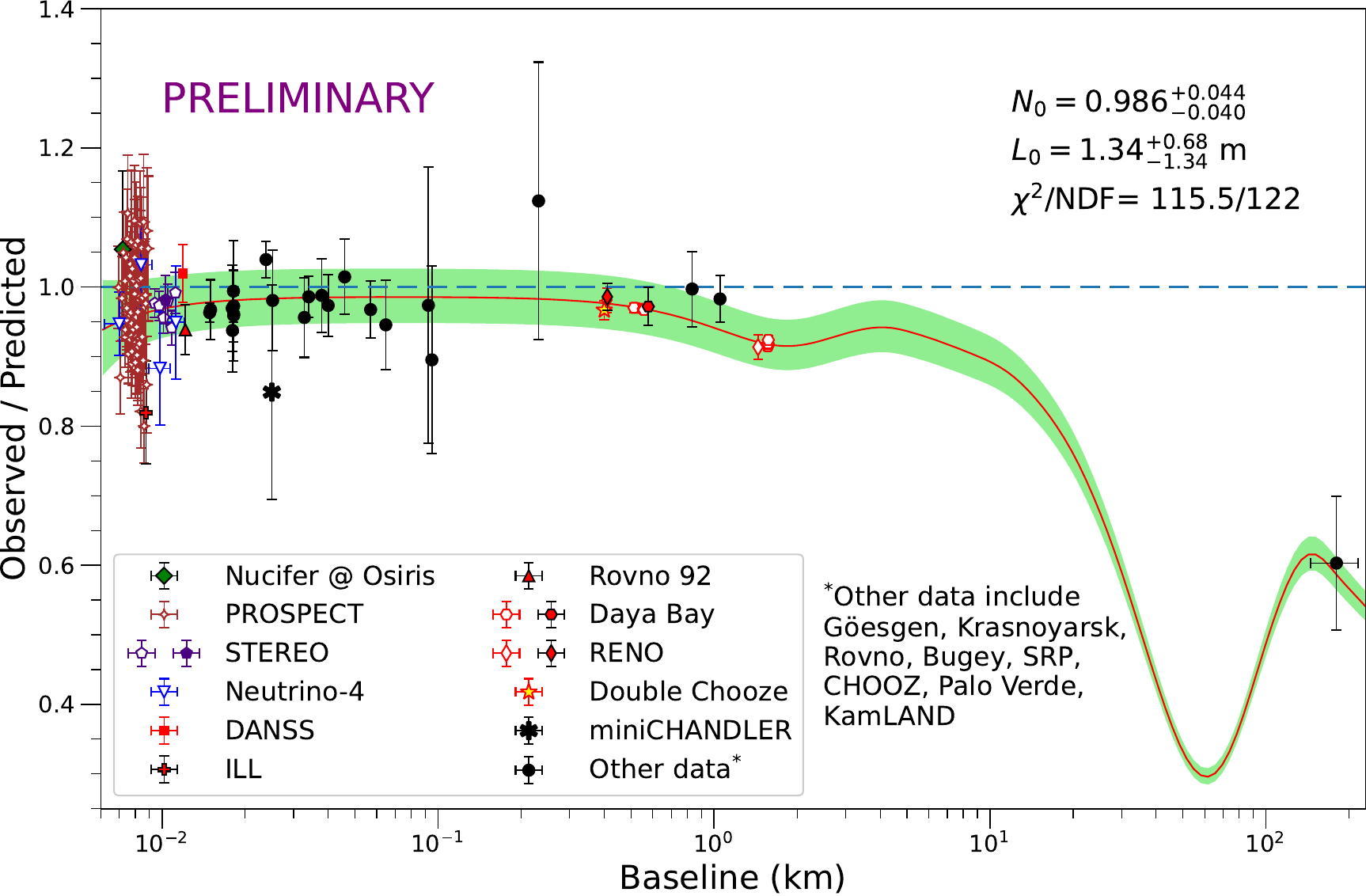}                   
\caption{
Ratio of observed to predicted rates for the KI $\overline\nu_e$ spectrum~\cite{Kopeikin:2021ugh}.
The solid line is the best fit to the data using the theoretical model~\eqref{eq:fit_prediction}, and the band
corresponds to the 68\% CL.
Filled points represent absolute measurements, while open points denote relative measurements shifted
to fit the curve.
The error bars do not include the overall normalization uncertainty.
As can be seen, the KI model requires practically no renormalization; the $p$-value is $64.8\%$.
References to experimental details can be found in Ref.~\cite{Naumov:2021vds}.
}
\label{fig:fit_results_KI}
\end{figure}

In our previous works, we discussed the hypothesis that ISLV could be at least partially responsible for the anomalies
observed in short-baseline (SBL) reactor $\overline\nu_e$ experiments (RAA)~\cite{Naumov:2017pgt,Naumov:2021vds} and
in gallium-based calibration experiments with artificial radioactive sources~\cite{Naumov:2021vds}. 
Within our framework, these SBL data are analyzed using the short-distance limit of LBL asymptotics.
To study the possible ISLV effect, we analyzed reactor data using the following theoretical model:
\begin{equation}
\label{eq:fit_prediction}
T(L;N_0,L_0) = {N_0} \, \langle P^{3\nu}_{\surv}(L)\rangle \left(1-L_0^2/L^2\right),
\end{equation}
where
\begin{equation}
\langle P^{3\nu}_{\surv}(L)\rangle = \dfrac{\int\limits_0^\infty dE \sum_k f_k P^{3\nu}_{\surv}(L,E)\sigma(E) S_k(E)}{\int\limits_0^\infty dE \sum_k f_k \sigma(E) S_k(E)}.
\end{equation}
Here $N_0$ is a free normalization parameter, $f_k$ is the fraction of the main fissile isotopes contributing to the 
$\overline{\nu}_e$ flux with an energy spectrum $S_k(E)$, and $\sigma(E)$ is the IBD cross section calculated with radiative
corrections~\cite{Ivanov:2013cga}.
$P^{3\nu}_{\surv}$ is the $\overline{\nu}_e$ survival probability within the standard $3\nu$ mixing scheme:
\begin{align*}
P^{3\nu}_{\surv}(L,E) =  1-\sin^2\left(2\theta_{13}\right)\left(\cos^2\theta_{12}\sin^2\Delta_{31}
+ \sin^2\theta_{12}\sin^2\Delta_{32}\right)
-\cos^4\theta_{13}\sin^2\left(2\theta_{12}\right)\sin^2\Delta_{21},
\end{align*}
where $\Delta_{ij} \approx 1.267\Delta m_{ij}^2 L/E$ (with $\Delta m_{ij}^2$ in $\text{eV}^2$, $L$ in m, and $E$ in MeV). 
We performed fits treating $L_0$ and $N_0$ as free parameters across various antineutrino prediction models. 
Fig.~\ref{fig:fit_results_KI} shows the results obtained using the Kurchatov Institute (KI) $\overline\nu_e$ 
spectrum~\cite{Kopeikin:2021ugh}. 
The analysis points toward a potential ISLV effect, as the best-fit value of $L_0$ is non-zero; 
however, the available data are insufficient to constrain its lower bound. 
Calculations with other $\overline{\nu}_e$ spectrum models show that $N_0$ depends heavily on the prediction model,
while $L_0$ exhibits remarkable robustness against these variations.

Let us examine the DANSS experiment in more detail. Utilizing a movable detector placed close to a commercial nuclear reactor,
it features remarkably low statistical uncertainties. However, the data are affected by a cosmic-ray muon background that
varies with the detector position. 
Despite the significant overburden, the record precision of DANSS makes the remaining 
muon background critical for testing the ISLV effect, as seasonal and geometric 
variations distort the baseline dependence. Consequently, monitoring this background 
with a dedicated, mobile precision muon counter could eliminate these induced shape 
alterations and clarify the status of ISLV.

Using Eq.~\eqref{L0} and assuming that $\mean{\sigma_{\eff}}$ is the same for both reactor and gallium calibration
experiments, $\mean{\sigma_{\eff}^{\Ga}} \approx \mean{\sigma_{\eff}^{\react}} = \mean{\sigma_{\eff}}$, --
which is a plausible working hypothesis, albeit lacking a rigorous theoretical basis --
we can evaluate $L_0 \sim \mean{E_\nu} / \mean{\sigma_{\eff}}^2$ for the gallium experiments:
\begin{equation}
\label{L_0_Ga}
L_0^{\Ga} \sim L_0^{\react} \left(\mean{E_\nu^{\Ga}}/\mean{E_\nu^{\react}}\right)
\approx 26_{-26}^{+14}\;\text{cm}.
\end{equation}
This estimate yields a result compatible with the GALLEX and SAGE data, as well as with the BEST detector data in
the \emph{outer} target ($R_{\text{out}}=0.77\pm 0.05$). 
This value is, however, incompatible with the BEST data in the \emph{inner} target ($R_{\text{in}}=0.79\pm 0.05$).
But, the long-baseline asymptotic validity condition $L \gg L_0^{\Ga}$ does not hold within the inner zone.
We emphasize that these are only order-of-magnitude estimates, as the wave packet formation conditions for
the respective nuclei involved in (anti)neutrino production and detection in the two environments
differ significantly.

Modern neutrino and antineutrino experiments (e.g., DANSS, KATRIN, MiniBooNE) indicate that the light sterile neutrino
hypothesis is highly disfavored and cannot resolve the short-baseline (SBL) anomalies.
Concurrently, Ref.~\cite{Cadeddu:2025ueh} has revisited neutrino capture cross sections on $^{71}\text{Ga}$ beyond
leptonic wave-function factorization, reporting a $\sim$20\% reduction that could explain the Gallium Anomaly.
This revision does not rule out the ISLV effect; instead, both phenomena could contribute simultaneously.
Notably, ISLV does not alter the global oscillation landscape, as it manifests only at short distances where
standard oscillations have not yet developed. Conversely, the modified neutrino capture cross section on
$^{71}\text{Ga}$ requires a re-evaluation of global fits, which would likely shift the solar neutrino mixing parameters,
particularly $\theta_{12}$. This would imply that $L_0^{\Ga}$ is compatible with zero, corresponding to the lower bound
of the estimate~\eqref{L_0_Ga}.

\section{Conclusion}
The QFT approach to neutrino propagation predicts that the classical inverse-square law can be broken at
macroscopic distances, manifesting through distinct USBL and LBL effects. 
The scales of this violation are governed by the wave-packet spreads of the in- and out-states at the neutrino 
production and detection vertices. 
Available reactor data indicate such deviations.
Upon proper energy rescaling, the best-fit value of the scale parameter $L_0$, obtained with a reasonable
$\chi^2/\text{NDF}$ and $p$-value, is consistent with the results of neutrino experiments with artificial sources.

\bibliographystyle{JHEP}
\bibliography{references}

\end{document}